\documentclass[aps,prd,reprint,amsmath,amssymb,superscriptaddress,nofootinbib,longbibliography,floatfix]{revtex4-2}
\usepackage[T1]{fontenc}
\usepackage[utf8]{inputenc}
\usepackage{lmodern}
\usepackage{bm,graphicx,siunitx,xcolor}
\usepackage[caption=false]{subfig}
\usepackage{microtype}
\PassOptionsToPackage{hyphens}{url}
\usepackage{url}
\usepackage[colorlinks=true,linkcolor=blue!55!black,citecolor=blue!55!black,urlcolor=blue!55!black]{hyperref}
\usepackage{booktabs,array}
\newcommand{\rtA}[1]{\parbox[t]{0.16\textwidth}{\raggedright #1\strut}}
\newcommand{\rtB}[1]{\parbox[t]{0.16\textwidth}{\raggedright #1\strut}}
\newcommand{\rtC}[1]{\parbox[t]{0.28\textwidth}{\raggedright #1\strut}}
\newcommand{\rtD}[1]{\parbox[t]{0.28\textwidth}{\raggedright #1\strut}}

\begin{document}

\title{Memory burden and diffuse gamma-ray limits on primordial black hole abundance: the effects of Kerr spin, two-peak and continuous mass functions}

\author{Kai-Wen Xiang}
\email{xiangkw3@mail2.sysu.edu.cn}
\affiliation{School of Physics, Sun Yat-sen University, Guangzhou, Guangdong, People's Republic of China}
\author{Si-Yu Chen}
\email[Corresponding author: ]{chensiyu@mail.sysu.edu.cn}
\affiliation{School of Physics, Sun Yat-sen University, Guangzhou, Guangdong, People's Republic of China}
\author{Hong-Hao Zhang}
\email[Corresponding author: ]{zhh98@mail.sysu.edu.cn}
\affiliation{School of Physics, Sun Yat-sen University, Guangzhou, Guangdong, People's Republic of China}
\author{Tiberiu Harko}
\email{tiberiu.harko@aira.astro.ro}
\affiliation{Faculty of Physics, Babe\c s-Bolyai University, Kog\u alniceanu Street,
	Cluj-Napoca 400084, Romania}
\affiliation{Astronomical Observatory, 19
	Cire\c silor Street, 400487 Cluj-Napoca, Romania}

\begin{abstract}
Memory burden (MB) can allow primordial black holes (PBHs) lighter than $10^{15}$ g to survive to today, with PBHs of different masses existing at different evaporation stages. We study the consequences for diffuse gamma-ray limits using BlackHawk spectra and INTEGRAL/SPI, COMPTEL, EGRET, Fermi-LAT and LHAASO data. For Kerr PBHs, we find that faster early mass loss moves the MB onset to a larger initial mass ($7.8\times 10^{14}\rightarrow 9.7\times 10^{14}$ g for $a_{*,i}=0\rightarrow0.9$, $q=0.5$). For a sharp onset, the Galactic limit can therefore be weaker for rotating PBHs than for nonrotating ones of the same initial mass. Smoothing the onset can reverse this ordering near the transition. For a two-peak mass function in the Frozen prescription we derive the MB index above which adding light PBHs weakens the limit on the total present abundance. Moreover, we show that the allowed abundance can grow by at most a factor of two relative to the weaker single-component limit.  For continuous mass functions at fixed present abundance, the low-mass tail tightens the Galactic limit when it supplies a larger share of the photons in the common limiting bin than of the surviving mass, and relaxes it for a smaller share. For a lognormal distribution (median $10^{15}$ g, $\sigma=1$) and our reference evaporation rate, restoring the tail below the onset mass tightens the Galactic limit by $32\%$ for Hawking evaporation and relaxes it by $30\%$ for Running evolution at $k=0.10$. Changing the low-temperature evaporation rate shifts the onset mass and can reverse the result at a fixed cut. The high-mass wing sets a $k$-independent bound on the total abundance.
\end{abstract}
\maketitle

\tableofcontents

\section{Introduction}
\label{sec:introduction}

Dark matter accounts for most of the matter in the Universe~\cite{N_bertone2005particle}, yet searches for particle dark matter have so far yielded no conclusive detection~\cite{N_aalbers2025dark,N_bo2025dark,N_mcdaniel2024legacy}. Primordial black holes (PBHs) could constitute part or all of the dark matter~\cite{N_carr2022primordial,N_carr2020primordial,N_green2021primordial}. They may form in the early Universe through the collapse of overdense regions~\cite{N_zel1966hypothesis,N_hawking1971gravitationally,N_carr1974black}, phase transitions~\cite{N_jedamzik1997primordial,N_schmid1999amplification}, or the evolution of topological defects~\cite{N_hawking1989black,N_polnarev1991formation}. During radiation domination the horizon mass $M_{\rm hor}\sim c^3t/G$ at the time $t$ of horizon reentry sets the characteristic mass of a collapsing overdensity~\cite{N_green2021primordial,N_carr2020primordial}. PBHs formed earlier can therefore have much smaller masses. A variety of observations constrain the PBH abundance over a wide mass range~\cite{N_carr2021constraints}.

For PBHs with masses of order $10^{15}\,\mathrm{g}$ or less, an important constraint comes from Hawking radiation. Hawking showed that quantum fields in the vicinity of a black hole give rise to a nearly thermal spectrum of emitted particles~\cite{N_hawking1974black,N_hawking1975particle}. The temperature of a Schwarzschild black hole is inversely proportional to its mass. As it evaporates, the temperature rises and more particle species become accessible. Photons emitted directly by the black hole and secondary photons from the fragmentation and decay of other particles both contribute to the diffuse gamma-ray background~\cite{N_PhysRevD.13.198,N_arbey2019blackhawk}. In the usual estimate, a nonrotating PBH with an initial mass $M_*\sim5\times10^{14}\,\mathrm{g}$ completes its evaporation today~\cite{N_carr2010new,N_carr2021constraints}. The Galactic signal comes from surviving PBHs, whereas the extragalactic background also contains photons emitted by PBHs that have since evaporated~\cite{R_Cholis2026}.

Recent work on the quantum properties of black holes has raised the possibility that evaporation slows down well before the black hole reaches the end of its semiclassical lifetime. Dvali~\cite{2018arXiv181002336D} showed in a microscopic model that stored information can affect the lifetime of a quantum state. Motivated by applications to black holes~\cite{N_dvali2020black,N_dvali2024memory}, we ask how a delayed reduction in the evaporation rate changes the photon yield of a population with a range of initial masses.

In the quantum $N$-portrait, a black hole is a condensate of soft gravitons and evaporation corresponds to its depletion~\cite{N_dvali2013black,N_dvali2014black}. Dvali et al.~\cite{N_dvali2020black,N_dvali2024memory} argued that as a black hole loses mass, the increasing energy cost of maintaining the information stored in it can suppress further evaporation. This memory-burden (MB) effect could allow PBHs with initial masses well below $M_*$ to survive until today~\cite{T_Alexandre2024,N_thoss2024breakdown}. Its observational consequences have been studied using gravitational waves~\cite{N_bhaumik2024memory,N_balaji2024probing}, high-energy neutrinos~\cite{T_ChianeseNeutrino2025}, and gamma rays~\cite{N_thoss2024breakdown,N_chianese2025gamma,T_Dondarini2025}. Here we ask how the survival of these light PBHs affects the abundance limits inferred from diffuse gamma rays.

Rotation and memory burden can have opposite effects on the evaporation rate. Spin changes the greybody factors and the particle emission rates~\cite{N_page1976particle}. For ordinary Hawking evaporation, Arbey, Auffinger, and Silk studied the effects of spin and of the width of the mass distribution on limits from the isotropic gamma-ray background~\cite{R_ArbeySpin2019}. In the presence of memory burden, the faster early mass loss of a rapidly rotating PBH may bring it into the suppressed phase sooner. Of two PBHs born with the same mass, the one with the larger initial spin may then be the fainter source today.

PBHs of different masses may likewise be at different stages of evaporation. If the primordial curvature power spectrum is enhanced on two scales, the corresponding perturbations reenter the horizon at different times and may give rise to two peaks in the PBH mass function~\cite{R_ZhangDoublePeak2021,R_CarrKuhnelMultimodal}. Approximating each peak by a monochromatic component~\cite{ProfumoDichromatic2025} allows us to vary the mass ratio and the relative abundance separately. Of particular interest is the case in which the lighter PBHs have entered the MB phase while the heavier ones still radiate at the Hawking rate. At fixed abundance of the heavy component, adding the light component can only increase the intensity. At fixed total PBH abundance today, however, light PBHs replace some of the heavy ones. The change in intensity then depends on how many photons each component emits per unit surviving mass.

Even if PBHs form at a single characteristic horizon mass, critical collapse can extend the initial distribution to lower masses~\cite{T_NiemeyerJedamzik1998,T_GreenLiddle1999,T_KuhnelRampfSandstad2016,T_Gow2022}. Carr et al.~\cite{T_Carr2016GalacticGamma} studied the Galactic gamma rays from the low-mass tail that ordinary evaporation produces in the present mass distribution. Here we define the tail in terms of \emph{initial} mass. We compare the limits obtained with and without the low-mass end of the same distribution, tracing both the mass that survives and the photons emitted today. For distributions centered near $10^{15}\,\mathrm{g}$, a tail that tightens the limit under ordinary evaporation can relax it once evaporation is suppressed.

The present paper is organized as follows. The evaporation properties and the mass functions of primordial black holes are reviewed in Section~\ref{sec:method}. In particular, we discuss the Hawking radiation, the memory burden effect, the role of the spin in the evaporation time, as well as the mass function and the present abundance of PBHs.  The astrophysical properties of the diffuse gamma-ray background are presented in Section~\ref{sec:criterion}, where we discuss the extragalactic and galactic emissions, as well as the critical suppression index for a dichromatic function and the effects of the low-mass tail on the abundance limits.  Section~\ref{sec:results} presents the results of our investigations on the role of the memory burden effect and the diffuse gamma-ray limits on primordial black holes.  We discuss in detail our findings in Section~\ref{sec:robust}, and we conclude our work in Section~\ref{sec:end}. The numerical method used in the present study and the model dependence on the parameters are presented in Appendix~\ref{sec:clock}.

\section{Evaporation and mass functions of primordial black holes}
\label{sec:method}
\subsection{Hawking radiation and the memory burden effect}

For a Schwarzschild black hole of mass $M$, the Hawking temperature $T_{\rm H}$ and the Bekenstein--Hawking entropy $S$ in units of Boltzmann's constant $k_{\rm B}$ are~\cite{N_hawking1975particle,N_bekenstein1973black}
\begin{equation}
 k_{\rm B}T_{\rm H}=\frac{\hbar c^3}{8\pi GM},\qquad
 S=\frac{4\pi GM^2}{\hbar c}.
 \label{eq:thermo}
\end{equation}
where $G$ is Newton's constant, $c$ is the speed of light, and $\hbar$ is the reduced Planck constant. The number of primary photons emitted per unit energy and time is~\cite{N_PhysRevD.13.198,N_arbey2019blackhawk}
\begin{equation}
 \frac{d^2N_\gamma^{\rm prim}}{dE\,dt}=\frac{1}{2\pi\hbar}
 \frac{\Gamma_\gamma(E,M)}{\exp[E/(k_{\rm B}T_{\rm H})]-1},
 \label{eq:primary}
\end{equation}
where $E$ is the photon energy and $\Gamma_\gamma$ is the greybody factor summed over angular modes and polarizations. The greybody factors describe transmission through the potential barrier outside the black hole. They depend on the mass and spin of the black hole and on the species and energy of the emitted particle. The total photon spectrum $Q_\gamma\equiv d^2N_\gamma/(dE\,dt)$ includes primary photons and secondary photons from fragmentation and decays~\cite{N_arbey2019blackhawk,T_ArbeyAuffinger2021}. Integrating the energy carried by all primary species gives the semiclassical mass-loss rate $\dot M_{\rm H}=-\mathcal P(M)/M^2$, where $\mathcal P(M)$ depends on the accessible particle degrees of freedom.

As Hawking radiation reduces the mass $M(t)$ from its initial value $M_i$, we assume that memory burden becomes important at the time $t_{\rm on}$ at which $M=qM_i$, with $0<q<1$. Following the two prescriptions discussed in Sec.~2.4 of Thoss et al.~\cite{N_thoss2024breakdown}, we write the mass-loss and photon emission rates as
\begin{align}
 \dot M(t) &= A(t)\,\dot M_{\rm H}(M_{\rm em}), \label{eq:mass}\\
 Q_\gamma(E,t) &= A(t)\,Q_{\gamma}^{\rm H}(E;M_{\rm em}). \label{eq:source}
\end{align}
where $\mathrm H$ denotes the semiclassical rates and $M_{\rm em}$ is the mass at which they are evaluated. Before onset, $A=1$ and $M_{\rm em}=M(t)$. For a sharp onset, the subsequent evolution obeys
\begin{equation}
 A=S(M_{\rm em})^{-k}, \qquad
 M_{\rm em}=
 \begin{cases}
 qM_i & \text{(Frozen)},\\
 M(t) & \text{(Running)}.
 \end{cases}
 \label{eq:model}
\end{equation}
In the Frozen prescription the spectrum and mass-loss rate at onset are multiplied by $S(qM_i)^{-k}$ and held fixed thereafter. In the Running prescription both rates evolve with the instantaneous mass. The index $k$ controls the suppression. Positive integer exponents have been considered in parametrizations of the MB lifetime~\cite{T_DvaliZantedeschiZell2025}. To locate the change in the abundance limit we treat $k$ as a continuous phenomenological parameter. The Running prescription at $k=0$ recovers ordinary Hawking evaporation.

\subsection{Evaporation time and initial spin}

Whether a PBH has entered the MB phase by today depends on the time it takes to evaporate from $M_i$ to $qM_i$. We neglect the formation time compared with the age of the Universe, $t_0=4.35\times10^{17}\,\mathrm{s}$, and denote the present mass by $M_0=M(t_0)$. For a nonrotating PBH the initial mass $M_{\rm tr}$ just reaching the onset of suppression today satisfies
\begin{equation}
 t_0=t_{\rm on}(M_{\rm tr})=
 \int_{q M_{\rm tr}}^{M_{\rm tr}} \frac{dM}{-\dot M_{\rm H}(M)} .
 \label{eq:onset}
\end{equation}
Only the semiclassical mass-loss rate enters this equation. Unless otherwise stated, we take $q=0.5$, for which our tabulated rate gives $M_{\rm tr}=7.76\times10^{14}\,\mathrm{g}$. PBHs born above this mass still radiate at the Hawking rate.

For $M_i<M_{\rm tr}$, survival also depends on the mass lost after onset. Writing $m=qM_i$ and $v_{\rm SC}(M)=-\dot M_{\rm H}(M)$, we obtain from Eqs.~\eqref{eq:mass} and \eqref{eq:model} the time to evaporate from $m$ to $M$,
\begin{align}
 t-t_{\rm on}&=\frac{(m-M)S(m)^k}{v_{\rm SC}(m)}
 &&\text{(Frozen)},\\
 t-t_{\rm on}&=\int_M^m\frac{S(u)^k}{v_{\rm SC}(u)}\,du
 &&\text{(Running)}.
 \label{eq:mb_speed}
\end{align}
If $\mathcal P$ is constant and the final mass is negligible, the remaining lifetime at onset is $m^3S(m)^k/\mathcal P$ in the Frozen prescription. In the Running prescription it is shorter by a factor $3+2k$, since the rate of mass loss increases as the black hole becomes lighter. A PBH that survives in one prescription may therefore have evaporated in the other. If $M_{\min}$ is the initial mass for which the total lifetime equals $t_0$, the PBHs in the MB phase today have $M_{\min}<M_i\le M_{\rm tr}$.

For a Kerr black hole of angular momentum $J$, let $a_*=cJ/(GM^2)$ and $\chi=\sqrt{1-a_*^2}$. The temperature is $T_{\rm K}=2\chi T_{\rm H}/(1+\chi)$, and the emission rates also depend on the horizon angular velocity and the greybody factors of the individual modes~\cite{N_page1976particle,R_ArbeySpin2019}. In units $G=\hbar=c=1$, we have $a_*=J/M^2$. We use the Page coefficients $f_{\rm P}=-M^2\dot M_{\rm H}$ and $g_{\rm P}=-M\dot J_{\rm H}/a_*$~\cite{N_page1976particle,N_arbey2019blackhawk,R_ArbeySpin2019} and assume that memory burden suppresses the energy and angular momentum loss rates by the same factor. The coupled equations then read
\begin{equation}
 \dot M=-A\frac{f_{\rm P}}{M^2}, \qquad
 \dot a_*=-A\frac{a_*}{M^3}(g_{\rm P}-2f_{\rm P}).
 \label{eq:kerr-evolution}
\end{equation}
We evaluate the two coefficients and the photon spectrum at the instantaneous $M$ and $a_*$. We set $A=1$ before onset and $A=S_{\rm K}^{-k}$ afterwards, with $S_{\rm K}=S(M)(1+\chi)/2$, and multiply the photon spectrum by the same factor. A related treatment of Kerr evaporation is discussed in Ref.~\cite{R_KerrMB2026}. The common factor cancels in $da_*/dM$ in Eq.~\eqref{eq:kerr-evolution}. Memory burden thus changes the time taken to move along the trajectory $a_*(M)$, while the initial spin can change when the PBH first reaches $qM_i$.

\subsection{Mass functions and present abundance}
\label{tail:sec:mb_population}\label{sec:normalization}

In a monochromatic population with a common initial spin, all PBHs reach $qM_i$ at the same time. An extended population can straddle $M_{\rm tr}$. To separate the contributions from either side, we first consider two narrow peaks at $M_{L,i}<M_{H,i}$. Profumo et al.~\cite{ProfumoDichromatic2025} represent such a dichromatic mass function by two weighted delta functions. We use $\psi(M_i)d\ln M_i$ for the fraction of the initial PBH mass in a logarithmic mass interval, normalized to $\int\psi(M_i)d\ln M_i=1$. In this convention the dichromatic mass function is
\[
 \begin{aligned}
 \psi(M_i)={}&w\,\delta\!\left(\ln\frac{M_i}{M_{L,i}}\right)\\
 &+(1-w)\,\delta\!\left(\ln\frac{M_i}{M_{H,i}}\right),
 \end{aligned}
\]
where $w$ is the initial mass fraction in the light peak. Varying the mass ratio can place the two peaks on opposite sides of the onset boundary. Varying $w$ then changes their relative contributions to the signal while leaving their evaporation histories unchanged. We take the PBHs in the dichromatic and continuous distributions to be nonrotating.

For a continuous mass function, the fraction in the MB phase depends on the peak width and on the shape of the low-mass tail. We consider lognormal (LN) and generalized critical-collapse (GCC) distributions~\cite{N_carr2017primordial,T_Gow2022},
\begin{align}
 \psi_{\rm LN}(M_i)&=\frac{e^{-\ln^2(M_i/M_{\rm ref})/(2\sigma^2)}}{\sqrt{2\pi}\sigma},\\
 \psi_{\rm GCC}(M_i)&=\frac{\beta\,(M_i/\mu)^{\alpha+1} e^{-(M_i/\mu)^\beta}}{\Gamma[(\alpha+1)/\beta]}.
\end{align}
For the lognormal, $M_{\rm ref}$ is the median initial mass and $\sigma$ is the standard deviation of $\ln M_i$. We use $\sigma=0.5$ and 1. For the GCC distribution we set $\alpha=1$ and $\beta=2.78$ and take $M_{\rm ref}=\mu(\alpha/\beta)^{1/\beta}$, the mode of the distribution $\psi_{\rm GCC}/M_i$ per unit mass.

At fixed initial mass density, lighter PBHs are more numerous. For an initial comoving PBH mass density $\rho_i^{\rm com}$ the comoving number density in $d\ln M_i$ is
\[
 dn_i^{\rm com}=\frac{\rho_i^{\rm com}}{M_i}\,\psi(M_i)\,d\ln M_i .
\]
Let $Q_b(M_i)$ be the present photon emission rate in energy bin $b$ of one PBH born with mass $M_i$. Weighting the number density by $Q_b$ and by the remaining mass $M_0$, respectively, gives the photon rate per unit initial mass and the fraction of the initial mass that survives today,
\begin{align}
 \mathcal Q_b &= \int d\ln M_i\,\psi(M_i)\frac{Q_b(M_i)}{M_i},\\
 R_\rho &= \int d\ln M_i\,\psi(M_i)\frac{M_0(M_i)}{M_i}.
 \label{eq:rho}
\end{align}
The photon rate per unit surviving mass is therefore $\mathcal Q_b/R_\rho$, which reduces to $Q_b/M_0$ for a surviving monochromatic population. In an extended distribution the components lose different fractions of their initial masses and hence contribute with different weights to the present abundance~\cite{N_carr2017primordial,T_Bellomo2018,T_GortonGreen2024,T_MosbechPicker2022}. Moradi Asl et al.~\cite{T_MoradiAslChoubeyLund2026} also used a normalization by surviving mass in their study of neutrinos from memory-burdened PBHs.

We denote the present fraction of dark matter in PBHs by $f_{\rm PBH}=\rho_{\rm PBH,0}/\rho_{\rm DM,0}$. For two surviving components with present abundances $f_L$ and $f_H$, conservation of their comoving numbers gives
\begin{equation}
 r\equiv\frac{f_L}{f_H}=\frac{w}{1-w}\frac{M_{L,0}/M_{L,i}}{M_{H,0}/M_{H,i}},
 \qquad \alpha_0=\frac{r}{1+r},
 \label{eq:weights}
\end{equation}
where $\alpha_0$ is the fraction of the present PBH mass in the light component. If $\widehat I_{j,b}$ is the intensity in bin $b$ per unit present abundance of component $j$, the total intensity is
\begin{equation}
 I_b=\frac{f_{\rm PBH}}{1+r}
 \left(\widehat I_{H,b}+r\widehat I_{L,b}\right),
 \qquad f_{\rm PBH}=f_H+f_L .
 \label{eq:two}
\end{equation}
Thus two peaks that initially carry equal mass need not contribute equally to the present PBH abundance.

\section{Diffuse gamma rays and abundance limits}
\label{sec:criterion}\label{sec:obs}
\subsection{Extragalactic emission}

For a fixed present fraction $f_{j,0}$ of dark matter in one surviving component, its comoving number density is $n_{j,0}=f_{j,0}\rho_{{\rm DM},0}/M_{j,0}$. At observed energy $E_0$, the direct extragalactic intensity is evaluated as~\cite{R_Auffinger2022,N_thoss2024breakdown}
\begin{equation}
 \begin{aligned}
 \frac{dI^{\rm EG}}{dE_0}&=\frac{c}{4\pi}\sum_j \frac{f_{j,0}\rho_{{\rm DM},0}}{M_{j,0}}\,\mathcal{E}_j(E_0),\\
 \mathcal{E}_j(E_0)&=\int_0^{z_{\max}}\frac{dz}{H(z)}\,Q_{\gamma,j}[(1+z)E_0,t(z)].
 \end{aligned}
 \label{eq:egb_new}
\end{equation}
A photon observed at $E_0$ was emitted with energy $(1+z)E_0$ at cosmic time $t(z)$. The factor $1+z$ from the energy interval cancels the corresponding factor in $dt/dz=-1/[(1+z)H(z)]$. We use
\[
\begin{aligned}
 H(z)&=H_0\sqrt{\Omega_r(1+z)^4+\Omega_m(1+z)^3+\Omega_\Lambda},\\
 t(z)&=\int_z^\infty\frac{dz'}{(1+z')H(z')},
\end{aligned}
\]
with $\Omega_m=0.315$, $\Omega_r=9.2\times10^{-5}$, $\Omega_\Lambda=1-\Omega_m-\Omega_r$, and $\rho_{{\rm DM},0}=2.17\times10^{-30}\,\mathrm{g\,cm^{-3}}$. We fix $H_0$ by $t(0)=t_0$ and split the integral at the onset of suppression for each component.

For the broad mass ranges in Figs.~\ref{fig:wideone} and \ref{fig:widetwo}, we specify the comoving number density as $n_j=f_j\rho_{{\rm DM},0}/M_j$, where $M_j$ is the initial mass. We therefore use $f_j/M_j$ in place of $f_{j,0}/M_{j,0}$ in Eq.~\eqref{eq:egb_new}. The source weight $f_j$ is the initial comoving mass density of the component in units of the present dark matter density. We write $f$ for the single-mass weight. For two masses $M_1<M_2$, the heavy component has source weight $f_2$ and contributes $f_H=f_2M_{2,0}/M_2$ to the present abundance. For each initial mass and spin we use the time-dependent secondary photon spectrum and semiclassical lifetime $\tau$ from \textsc{BlackHawk}. We approximate the onset time by $t_q=(1-q^3)\tau$. After $t_q$ we hold the spectrum fixed at its value at $t_q$ multiplied by $S_q^{-k}$, with $S_q=2.6\times10^{10}(qM_i/\mathrm{g})^2$. Spin enters through the early emission history. To select long-lived sources we multiply the estimated semiclassical lifetime remaining at onset by $S_q^k$ and require $t_q+q^3\tau S_q^k>t_0$ for each component. This approximate lifetime criterion is used only for the broad mass ranges in Figs.~\ref{fig:wideone} and \ref{fig:widetwo}. Increasing the estimated remaining lifetime by a factor of three changes the selection of only one of the 393 sampled points.

We evaluate the kernel in Eq.~\eqref{eq:egb_new} from $t=1.198\times10^{13}\,\mathrm{s}$ to $t_0$, using $|dz|/H(z)=(1+z)\,dt$ and emitted energy $(1+z)E_0$. We integrate only over energies covered by each spectrum. Let $U_j$ denote $E_0\,dI_j/dE_0$ per unit weight and $D_b$ the corresponding measured intensity at $E_b$. With $\eta=f_1/f_2$,
\begin{equation}
 f_2^{\max}=\min_b\frac{D_b}{U_2(E_b)+\eta U_1(E_b)} .
 \label{eq:wide}
\end{equation}
For a single mass the denominator reduces to $U(E_b)$. We use 53 background measurements from HEAO, COMPTEL, EGRET, and Fermi-LAT~\cite{N_gruber1999spectrum,N_ruiz2016origin,N_strong2004new,N_ackermann2015spectrum}. Following Sec.~2.6 of Ref.~\cite{N_thoss2024breakdown}, we also compare the predicted direct extragalactic intensity with five measurements in the outer Galactic plane by LHAASO~\cite{N_cao2023measurement}. The resulting high-energy branches illustrate the transparent-propagation approximation. These measurements include Galactic emission and do not isolate the isotropic extragalactic background. We assume transparent propagation and neglect high-energy photon attenuation and electromagnetic cascades~\cite{N_chianese2025gamma}.

For the dichromatic population in Fig.~\ref{fig:egb} we instead normalize to the surviving mass in Eq.~\eqref{eq:egb_new}. We use the eight isotropic diffuse COMPTEL bins tabulated in \textsc{Isatis}~\cite{R_Auffinger2022,N_ruiz2016origin} and the Frozen spectrum after onset. We integrate the direct flux over $0\le z\le100$. For the observed energies of 0.8--33.5 MeV, the corresponding emitted energies are within the range of the tabulated photon spectra over this redshift interval.

\subsection{Galactic emission}

For the Galactic signal we assume that surviving PBHs trace the dark matter halo, described by an NFW profile~\cite{T_NavarroFrenkWhite1997},
\begin{equation}
 \rho_{\rm DM}(r)=\frac{\rho_s}{x(1+x)^2},\qquad x=\frac{r}{r_s}.
\end{equation} We use $\rho_s=0.0125\,M_\odot\,\mathrm{pc}^{-3}$, $r_s=17\,\mathrm{kpc}$, $R_\odot=8.5\,\mathrm{kpc}$ and a halo radius of $200\,\mathrm{kpc}$~\cite{T_McMillan2011}. Let $\overline J_b$ denote the line-of-sight integral of the halo mass density, averaged over the region associated with bin $b$. For solid angle $\Delta\Omega_b$ this gives
\begin{equation}
\overline J_b=\frac{1}{\Delta\Omega_b}
\int_{\Delta\Omega_b}d\Omega\int_{\rm l.o.s.}ds\,\rho_{\rm DM}[r(s,\Omega)] .
\end{equation}
Using Eq.~\eqref{eq:rho}, the intensity integrated over the bin is
\begin{equation}
 I_b^{\rm PBH}= f_{\rm PBH}\,\frac{\overline J_b}{4\pi}\frac{\mathcal Q_b}{R_\rho}.
\end{equation}

We use 45 Galactic diffuse bins from the \textsc{Isatis} compilation~\cite{R_Auffinger2022,T_Bouchet2011,T_Strong1994COMPTEL,N_strong1998comptel,N_strong1996gradient,N_strong2011interstellar}. The energy range extends from about 20 keV to 4.2 GeV. For Fermi-LAT we use $|l|<60^\circ$, $|b|<10^\circ$ as specified in the measurement~\cite{N_strong2011interstellar}. We use each measured bin intensity $I_b^{\rm obs}$ as a ceiling without subtracting an astrophysical background. Defining $\mathcal K_b=\overline J_b/(4\pi I_b^{\rm obs})$, let $C_b$ be the predicted intensity for unit present abundance divided by $I_b^{\rm obs}$. Requiring $f_{\rm PBH}C_b\le1$ in every bin gives
\begin{equation}
 C_b=\mathcal K_b\frac{\mathcal Q_b}{R_\rho},\qquad
 f_{\max}=\frac{1}{\max_b C_b}.
 \label{eq:envelope}
\end{equation}
The bin with the largest $C_b$ sets the limit and may change as the mass distribution varies. We also use the INTEGRAL/SPI spectrum obtained with an NFW spatial template~\cite{R_BerteaudSPI2022,R_SiegertSPIData}. We fold the photon spectrum through the released response and evaluate 22 channels from 51\,keV to 8\,MeV. We set the comparison level in each channel to $\max(0,d_b)+1.645\sigma_b$, with $d_b$ and $\sigma_b$ the fitted template rate and its reported statistical error. We compare abundance-limit ratios within this data set, so the common spatial normalization cancels. Since the two data sets overlap in exposure, we report their limits separately. These individual bin limits do not define a joint confidence level.

\subsection{Critical suppression index for a dichromatic mass function}

Consider a light component in the MB phase and a heavy component that still radiates at the Hawking rate. In the Frozen prescription the photon spectrum of the light component after onset depends on $k$ only through the suppression factor. We can therefore find the value of $k$ for which the limit on the total abundance equals the limit for the heavy component alone. Let $m=qM_{L,i}$ and define
\[
 y=S(m)^{-k},\qquad D=v_{\rm SC}(m)(t_0-t_{{\rm on},L}).
\]
The remaining mass of a surviving light PBH is $M_{L,0}=m-Dy>0$. Write $a_{j,b}=\mathcal K_b Q^{\rm SC}_{j,b}$, where the semiclassical photon rates for the light and heavy components are evaluated at $m$ and $M_{H,0}$, respectively. Equations~\eqref{eq:rho} and \eqref{eq:envelope} give the response of the mixture in each bin and the maximum response of the heavy component alone,
\[
 \begin{aligned}
 C_b&=\frac{w\,y\,a_{L,b}/M_{L,i}+(1-w)a_{H,b}/M_{H,i}}
 {w(m-Dy)/M_{L,i}+(1-w)M_{H,0}/M_{H,i}},\\
 C_H&=\max_b\frac{a_{H,b}}{M_{H,0}} .
 \end{aligned}
\]
For the mixture to allow at least as large a total abundance as the heavy component alone, $C_b\le C_H$ must hold in every bin. For $0<w<1$ this requires
\begin{align}
 y&\le\min_b y_b,\label{eq:yc}\\
 y_b&=\frac{C_Hm+\theta\Delta_b}{a_{L,b}+C_HD},\qquad
 \theta=\frac{(1-w)M_{L,i}}{wM_{H,i}},\\
 \Delta_b&=C_HM_{H,0}-a_{H,b}\ge0.
\end{align}
If the light component survives at the crossing and $0<\min_b y_b\le1$, its index is
\begin{equation}
 k_c=-\frac{\ln(\min_b y_b)}{\ln S(m)} .
 \label{eq:kc}
\end{equation}
In the heavy component's limiting bin, $\Delta_b=0$ and the crossing from that bin is independent of $w$. A different bin can have $\Delta_b>0$. Increasing $w$ then decreases $\theta$ and hence can only leave $k_c$ unchanged or shift it to larger values.

When different energy bins constrain the two components, the limit on the mixture can be weaker than either monochromatic limit. Let $h_b$ and $\ell_b$ be the responses per unit present abundance of the heavy and light populations. The mixture has inverse limit $\max_b[(1-\alpha_0)h_b+\alpha_0\ell_b]$ for present light fraction $\alpha_0$. Since each component contributes a nonnegative intensity, its abundance cannot exceed its individual monochromatic limit. Hence
\begin{equation}
 f_{\max}^{\rm mix}\le f_{\max}^H+f_{\max}^L.
 \label{eq:mixture_bound}
\end{equation}
For these bin-by-bin limits, the mixture can thus increase the allowed abundance by at most a factor of two relative to the weaker of the two monochromatic limits. Lehmann et al.~\cite{R_Lehmann2018} discuss the more general problem of optimizing the mass function.

\begin{figure*}[!t]
\centering
\includegraphics[width=.96\textwidth]{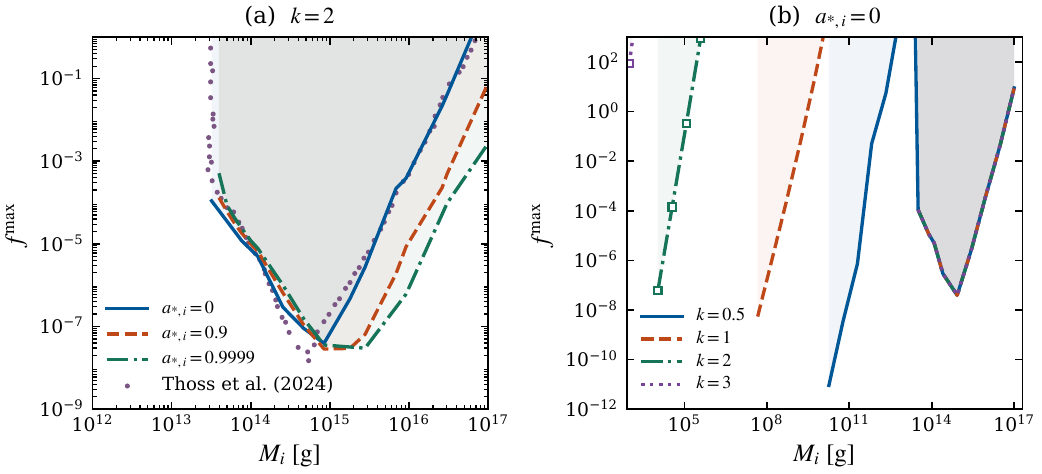}
\caption{Direct extragalactic limits on the single-mass weight $f$ for $q=0.5$. (a) Initial spin dependence at $k=2$. The dots show the $k=2$ curve of Thoss et al.~\cite{N_thoss2024breakdown} for reference. (b) Nonrotating PBHs for four values of $k$. Open squares mark the points controlled by the outer Galactic plane measurements. Shading indicates the region above the corresponding intensity ratios in the transparent-propagation approximation. Lines join sampled masses within each branch. At low masses some limits lie above the plotted range.}
\label{fig:wideone}
\end{figure*}

\begin{figure*}[!t]
\centering
\includegraphics[width=.94\textwidth]{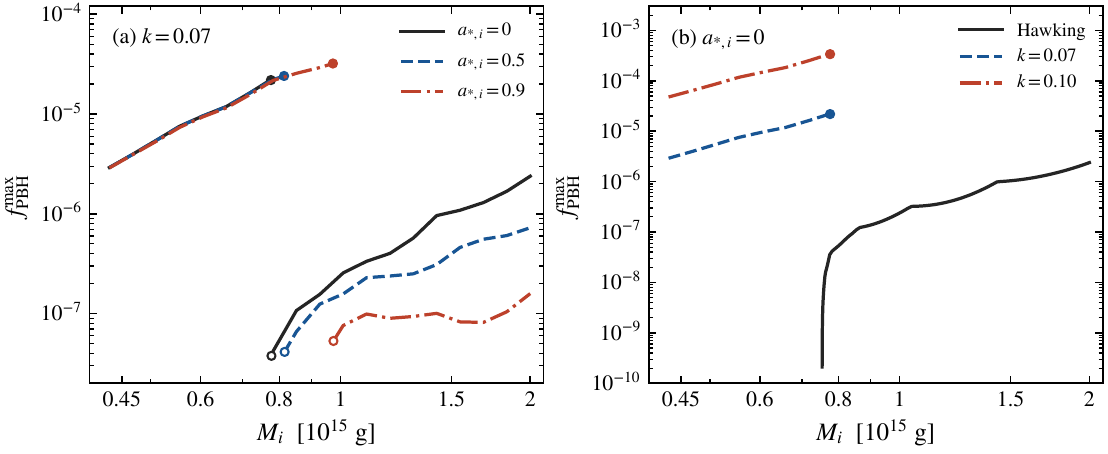}
\caption{Galactic limits on the total present abundance for monochromatic PBHs, with $q=0.5$ and Running evolution. (a) Initial spin dependence at $k=0.07$. Filled and open circles mark the nearest sampled masses on the MB and semiclassical sides, respectively. (b) Dependence on $k$ at zero spin. Above the onset mass the two MB predictions coincide with the ordinary Hawking curve. The black curve is calculated with the same Galactic data.}
\label{fig:kerr}
\end{figure*}

\subsection{Effect of the low-mass tail on the abundance limit}

In a continuous mass function the PBHs on either side of a cut at $M_{\rm cut}$ play the roles of the light and heavy components. We remove all PBHs with $M_i<M_{\rm cut}$ and compare the signals of the full and truncated distributions at the same total present abundance. The fraction of initial mass removed is
\[
 p=\int_0^{M_{\rm cut}}\psi(M_i)\,d\ln M_i .
\]
The corresponding fraction of the present PBH mass is $\alpha_0$. If both parts contain surviving PBHs, let $C_{>,b}$ and $C_{<,b}$ denote the responses per unit present abundance of the retained population and the tail, respectively. The ratio of the limits follows from Eq.~\eqref{eq:envelope},
\begin{equation}
  \mathcal R\equiv\frac{f_{\max}^{\rm full}}{f_{\max}^{\rm cut}}
  =\frac{\max_b C_{>,b}}{\max_b[(1-\alpha_0)C_{>,b}+\alpha_0 C_{<,b}]}.
  \label{eq:ratio}
\end{equation}
When the same bin sets both limits, let $r_\rho$ and $r_Q$ be the fractions of the surviving mass and of the photons in that bin supplied by the tail. We write
\begin{equation}
 r_\rho=\frac{R_{\rho,<}}{R_\rho}=\alpha_0,\quad
 r_Q=\frac{\mathcal Q_{<,b}}{\mathcal Q_b},\quad
 \Delta_{\rm tail}=r_Q-r_\rho .
\end{equation}
Here the subscript $<$ restricts the integrals to $M_i<M_{\rm cut}$. The retained population contributes photon and mass fractions $1-r_Q$ and $1-r_\rho$, respectively. Hence
\begin{equation}
 \mathcal R=\frac{1-r_Q}{1-r_\rho},\qquad
 \frac{1}{\mathcal R}-1=\frac{\Delta_{\rm tail}}{1-r_Q}.
 \label{eq:sign}
\end{equation}
If $r_Q>r_\rho$, restoring the tail increases the photon yield per unit surviving mass and tightens the abundance limit. If $r_Q<r_\rho$, the limit relaxes. We refer to this change of sign as a reversal. If the limiting bin changes, the two maxima in Eq.~\eqref{eq:ratio} must be taken separately. In either case the tail contributes a nonnegative intensity, so $(1-\alpha_0)\mathcal R\le1$. An increase in the allowed total abundance therefore never raises the upper limit on the retained component itself.

\section{Results}
\label{sec:results}
\subsection{Monochromatic mass functions and initial spin}
\label{sec:spin}

Figure~\ref{fig:wideone} shows the extragalactic limits on the source weight $f$ for monochromatic populations. The ordering of the curves in panel (a) depends on the initial mass. At $M_i=2.56\times10^{14}\,\mathrm{g}$ the nonrotating population gives the tightest limit. At $8.43\times10^{14}\,\mathrm{g}$ the limits for $a_{*,i}=0$, 0.9 and 0.9999 are $3.92\times10^{-8}$, $2.85\times10^{-8}$ and $3.57\times10^{-8}$, respectively. The lightest PBHs in panel (b) have already entered the suppressed phase by recombination. For $k=3$ even the limit at $10^3\,\mathrm{g}$ exceeds unity. At larger masses a growing part of the emission precedes onset and the curves for different $k$ overlap.

\begin{figure*}[!t]
\centering
\includegraphics[width=.96\textwidth]{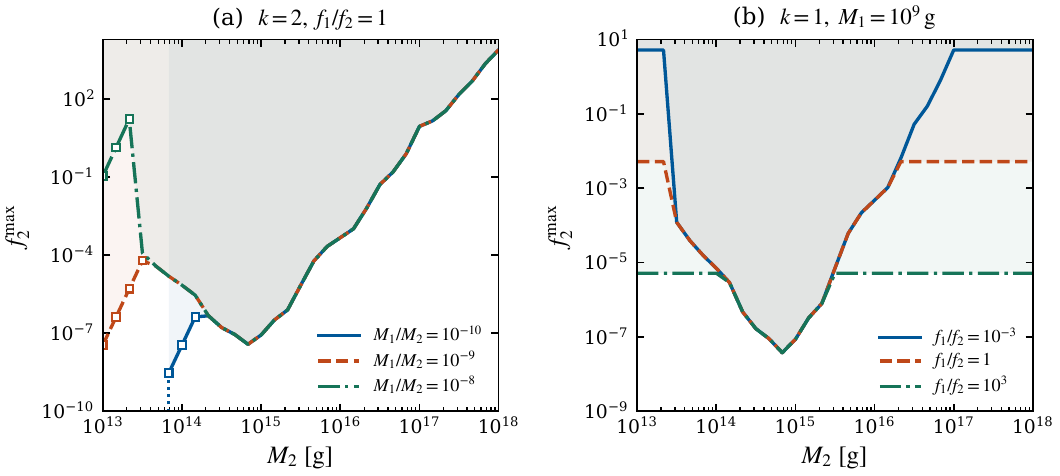}
\caption{Extragalactic bounds on the heavy source weight $f_2$ for $q=0.5$. (a) Mass ratios at equal weights and $k=2$. For $M_1/M_2=10^{-10}$ the first sampled pair passing the lifetime cut is at $M_2=6.81\times10^{13}\,\mathrm{g}$ (blue dotted guide). At the five lower masses the light component fails the cut. (b) Weight ratios at $M_1=10^9\,\mathrm{g}$ and $k=1$. Open squares and shading follow Fig.~\ref{fig:wideone}.}
\label{fig:widetwo}
\end{figure*}

\begin{figure*}[!t]
\centering
\includegraphics[width=.92\textwidth]{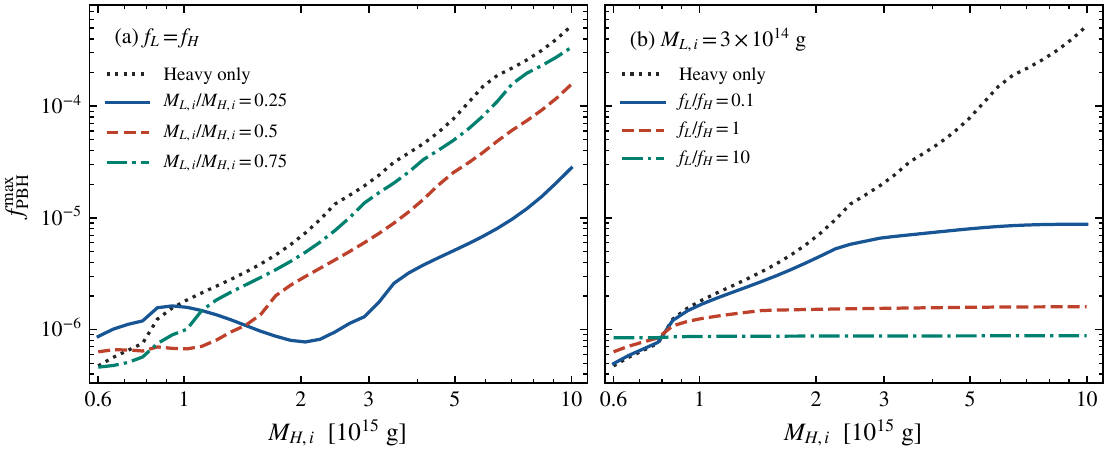}
\caption{Limits on the total present abundance $f_{\rm PBH}=f_L+f_H$ from direct extragalactic photons in eight COMPTEL bins, integrated over $0\le z\le100$. We use the Frozen prescription with $q=0.5$ and $k=0.10$. The left panel varies the initial mass ratio at fixed $f_L=f_H$. The right panel varies the present abundance ratio at fixed $M_{L,i}=3\times10^{14}\,\mathrm{g}$. Dotted curves show the limit for the heavy component alone.}
\label{fig:egb}
\end{figure*}

The extragalactic flux includes photons emitted when the PBHs were spinning faster. The Galactic signal probes their present stage of evaporation. We evolve the mass and spin together using Eq.~\eqref{eq:kerr-evolution} and normalize to the surviving mass. Figure~\ref{fig:kerr}(a) shows the resulting Galactic limits at $k=0.07$. At $q=0.5$, increasing the initial spin moves the onset mass from $7.76\times10^{14}\,\mathrm{g}$ for $a_{*,i}=0$ to $8.15\times10^{14}\,\mathrm{g}$ for $0.5$ and $9.74\times10^{14}\,\mathrm{g}$ for $0.9$. The two rotating populations have spins of only about 0.013 and 0.064 at these respective onset masses. Their early mass loss can nevertheless change their present stage of evaporation. At $M_i=8.51\times10^{14}\,\mathrm{g}$ in panel (a), the PBH with $a_{*,i}=0.9$ has entered the MB phase by today, while the nonrotating PBH is still in the semiclassical phase. The corresponding limits are $2.56\times10^{-5}$ and $1.07\times10^{-7}$. At $1.10\times10^{15}\,\mathrm{g}$ both holes are still in the semiclassical phase and the limit on rotating PBHs is tighter.

At zero spin the two values of $k$ in Fig.~\ref{fig:kerr}(b) give the same limit above $M_{\rm tr}$ because neither changes the early mass loss. Below $M_{\rm tr}$ the photon rate drops to a fraction $S^{-k}$ of its semiclassical value at onset. A sharp onset therefore gives two separate branches. The ordinary Hawking curve terminates near the survival threshold of $7.53\times10^{14}\,\mathrm{g}$ for the adopted mass-loss table. We can also fix $f_{\rm PBH}=1$ and ask which $k$ saturates the Galactic bound~\cite{N_thoss2024breakdown}. At the sampled masses from $4.30\times10^{14}$ to $7.50\times10^{14}\,\mathrm{g}$ PBHs with all three initial spins have reached the MB phase. The required $k$ falls from about 0.211 to 0.189. The spread between spins is at most $4.0\times10^{-4}$, comparable to the width of the interval used to bracket the root.

Close to the onset mass the ordering can also depend on how rapidly the emission declines. At $M_i=9.70\times10^{14}\,\mathrm{g}$ and $k=0.07$ the nonrotating limit is $1.97\times10^{-7}$. For $a_{*,i}=0.9$ we obtain $3.19\times10^{-5}$ for a sharp onset and $1.36\times10^{-7}$ for the geometric transition of Sec.~\ref{sec:smooth} with $\delta=0.05$. The rotating PBH has just reached onset and can still emit appreciably if the suppression sets in gradually.

\subsection{Dichromatic mass functions}
\label{sec:two}

\begin{figure*}[!t]
\centering
\includegraphics[width=.92\textwidth]{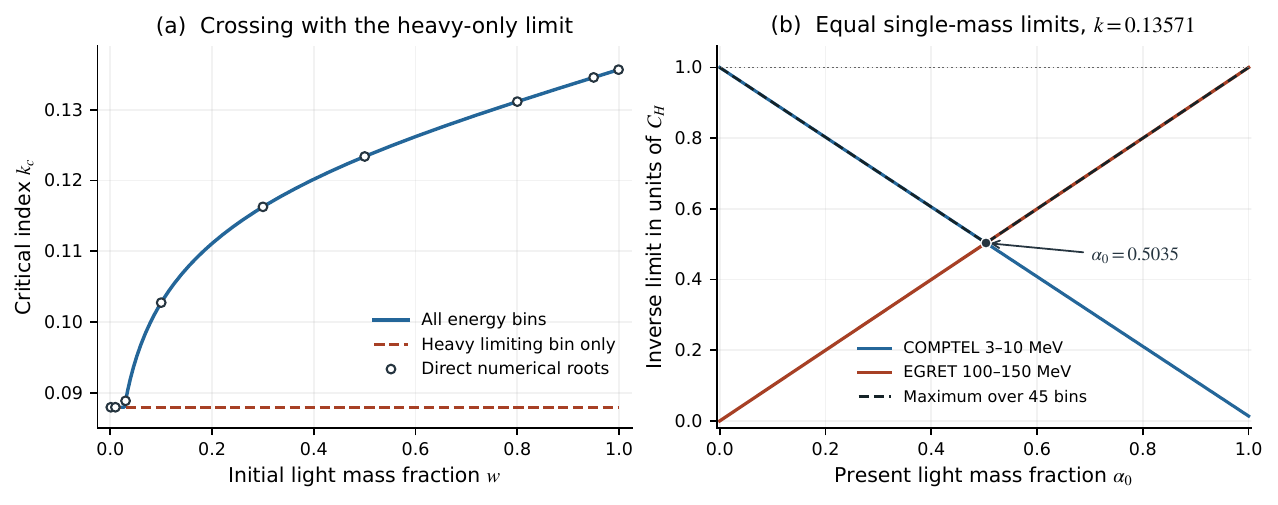}
\caption{Frozen two-component benchmark with $M_{L,i}=3\times10^{14}\,\mathrm{g}$, $M_{H,i}=10^{16}\,\mathrm{g}$, and $q=0.5$. (a) Critical $k$ as a function of the initial light mass fraction $w$. Open circles give numerical roots obtained with spectra evaluated at the two emission masses. (b) At $k\simeq0.13571$ the single-mass limits coincide. The two colored lines show the competing bin responses as functions of the present light mass fraction $\alpha_0$. The dot marks the minimum of the upper envelope over all 45 bins.}
\label{fig:two}
\end{figure*}

\begin{figure*}[!t]
\centering
\includegraphics[width=.92\textwidth]{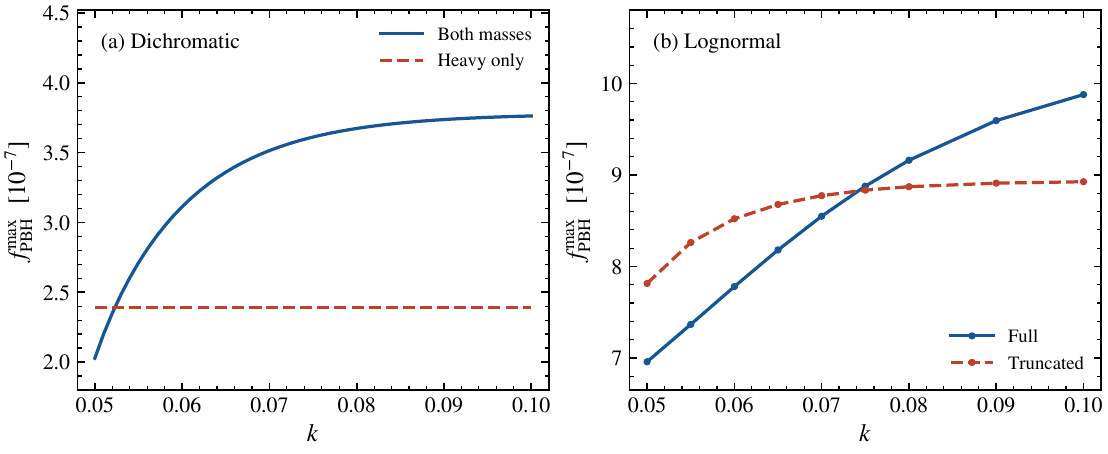}
\caption{Galactic upper limits on the total present abundance for the Running prescription with $q=0.5$. (a) The two components at $M_{L,i}=4\times10^{14}\,\mathrm{g}$ and $M_{H,i}=10^{15}\,\mathrm{g}$ have equal initial mass fractions (solid curve). The dashed curve gives the limit for the heavy component alone. (b) The solid curve shows the full lognormal distribution with $M_{\rm ref}=10^{15}\,\mathrm{g}$ and $\sigma=1$. The dashed curve shows the limit after removal of the lowest 20\% of the initial mass density.}
\label{fig:bridge}
\end{figure*}

At equal weights the three mass ratios in Fig.~\ref{fig:widetwo}(a) give nearly the same limit near $M_2=10^{15}\,\mathrm{g}$. At $M_2=10^{14}\,\mathrm{g}$ the stronger limit for $M_1/M_2=10^{-10}$ comes from the outer Galactic plane measurement at 631 TeV. Its separation from the other curves is sensitive to the treatment of high-energy photons. At fixed $M_1$ the light peak sets a nearly horizontal limit at large $M_2$ in Fig.~\ref{fig:widetwo}(b). When $U_2$ is negligible, Eq.~\eqref{eq:wide} gives $f_2^{\max}\propto\eta^{-1}$. Increasing the source weight of the light component cannot relax the limit on the weight of the heavy component.

Accounting for the mass retained by each peak gives the COMPTEL limits on $f_L+f_H$ in Fig.~\ref{fig:egb}. At equal present abundances and $M_{H,i}$ near $10^{15}\,\mathrm{g}$, the tightest of the three limits in the left panel occurs for $M_{L,i}/M_{H,i}=0.5$. In the right panel we fix the initial mass of the light component. The nearly horizontal limits follow from Eq.~\eqref{eq:two}. When the heavy component contributes negligibly in the relevant bins, $f_{\rm PBH}^{\max}\simeq(1+r)f_{L}^{\max}/r$, where $f_{L}^{\max}$ is the light-only limit. At $r=1$ this gives $1.60\times10^{-6}$, in agreement with the value at $M_{H,i}=10^{16}\,\mathrm{g}$.

\begin{figure*}[!t]
\centering
\includegraphics[width=.97\textwidth]{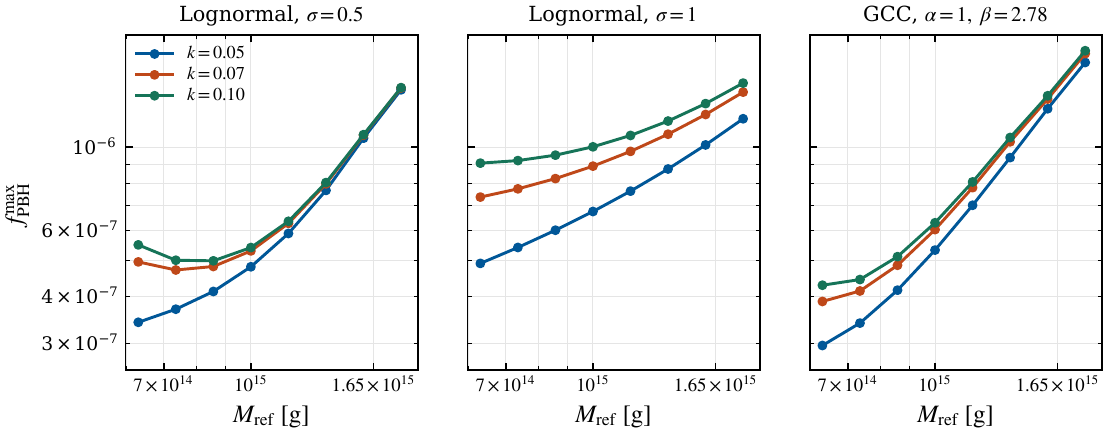}
\caption{Galactic gamma-ray abundance limits for full populations under Frozen evolution. Panels show lognormal $\sigma=0.5$, lognormal $\sigma=1$, and GCC ($\alpha=1,\beta=2.78$). Curves correspond to $k=0.05,\ 0.07,\ 0.10$; the vertical axis is $f_{\rm PBH}^{\max}$. The reference masses are defined in Sec.~\ref{tail:sec:mb_population}.}
\label{tail:fig:full_constraints}
\end{figure*}

\begin{figure*}[!t]
\centering
\includegraphics[width=.92\textwidth]{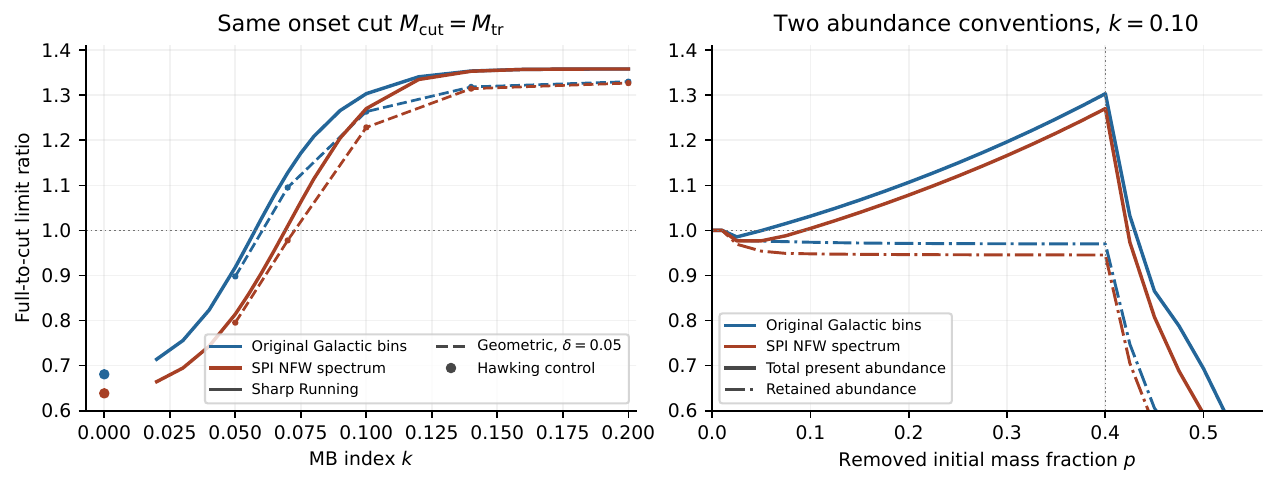}
\caption{Ratio of the abundance limits for the full and truncated distributions at $\sigma=1$, $M_{\rm ref}=10^{15}\,\mathrm{g}$, and $q=0.5$. The left panel uses $M_{\rm cut}=M_{\rm tr}$ for both the MB and Hawking calculations. The right panel compares the limits on the total present abundance and on the retained component alone, each relative to the limit for the truncated distribution. Here we use the Running prescription with sharp onset and $k=0.10$. The vertical line marks $M_{\rm cut}=M_{\rm tr}$.}
\label{fig:spi-check}
\end{figure*}

If the emission of the lighter PBHs is sufficiently suppressed, their inclusion can weaken the Galactic limit on the total present abundance. Figure~\ref{fig:two}(a) compares the critical index of Eq.~\eqref{eq:kc} with the crossing obtained from the full set of energy bins. The flat part of the curve is controlled by the bin that limits the heavy peak. Once another bin takes over, the crossing depends on the initial light fraction. Keeping only the original bin can shift $k_c$ by as much as 0.048 in the examples studied here. In Fig.~\ref{fig:two}(b) the two monochromatic limits coincide at $k\simeq0.13571$, with $f_{\max}^H=f_{\max}^L=3.93\times10^{-4}$. COMPTEL (3--10 MeV) sets the heavy limit and EGRET (100--150 MeV) sets the light limit. At $\alpha_0=0.5035$ the allowed total fraction reaches $7.82\times10^{-4}$, close to the sum in Eq.~\eqref{eq:mixture_bound}. In the limiting COMPTEL bin, the response of the light component per unit present abundance is only $1.37\%$ of that of the heavy component. Conversely, the heavy component contributes negligibly in the limiting EGRET bin. The resulting enhancement is 1.986.

Figure~\ref{fig:bridge}(a) shows the Galactic limits for the Running prescription. The two peaks initially carry equal mass. The light component has entered the MB phase while the heavy component still radiates semiclassically. At $k=0.05$ the light peak contributes 38\% of the photons in the limiting EGRET bin and 27\% of the surviving mass. Its inclusion lowers the limit by 15\%. At $k=0.10$ it contributes less than 1\% of the photons in that bin and 37\% of the mass, raising the limit on the total abundance by about 58\%. The two limits exchange order between $k=0.052$ and $0.053$.

\subsection{Continuous mass functions}
\label{tail:sec:results}\label{sec:cut}

In Fig.~\ref{fig:bridge}(b) we replace the discrete light component by the lowest 20\% of the initial mass density of a lognormal distribution. We compare the full distribution with the remainder after this cut. From $k=0.05$ to 0.10 the Galactic limit ratio rises from 0.890 to 1.107. Both distributions exhibit a reversal. At $k=0.07$ the discrete light peak already weakens the limit while the continuous tail still tightens it. Figure~\ref{tail:fig:full_constraints} shows the full-population constraints under Frozen evolution for $k=0.05,\ 0.07,\ 0.10$. Increasing $k$ relaxes the limits most at the low-mass end. The spread generally decreases at high reference masses, where most PBHs are still radiating at the Hawking rate. To isolate the effect of the tail we remove the lowest 5, 10, 20, 30 or 40\% of the initial mass density and compare each distribution with its uncut counterpart.

When the same energy bin sets both limits, a reversal occurs where $r_Q-r_\rho$ changes sign [Eq.~\eqref{eq:sign}]. For Frozen evolution at $M_{\rm ref}=10^{15}\,\mathrm{g}$, the sign of $\Delta_{\rm tail}$ changes between $k=0.05$ and 0.06 for the narrow lognormal ($\sigma=0.5$, $p=0.10$) and for the GCC distribution ($p=0.20$). For the broad lognormal ($\sigma=1$, $p=0.20$) it changes between 0.06 and 0.07. The latter crossing moves to $0.070<k<0.075$ in Running, as shown in Fig.~\ref{fig:bridge}(b).

\label{sec:spi-check}
For the same broad lognormal, the 20\% cut is at $4.31\times10^{14}\,\mathrm{g}$. To isolate the entire population that reaches the suppressed phase by today, we use Eq.~\eqref{eq:onset} to place the cut at $M_{\rm tr}=7.76\times10^{14}\,\mathrm{g}$ for $q=0.5$. This removes 40.0\% of the initial mass density. The EGRET bin from 70.5 to 101.3 MeV sets the Galactic limit for both distributions in the two examples in Fig.~\ref{fig:spi-check}. We keep this cut fixed when switching off MB and evolving the population under ordinary Hawking evaporation. The surviving part of the tail then carries only 0.79\% of today's PBH mass, but supplies 32.5\% of the photons in the limiting EGRET bin. The resulting ratio is $\mathcal R=0.681$. With sharp Running evolution at $k=0.10$ the mass fraction rises to 25.6\% and the photon fraction in that bin falls to 3.0\%. Equation~\eqref{eq:sign} gives $\mathcal R=1.303$, while the limit on the abundance of the retained component is $0.970$ times its value in the cut population. The same tail thus tightens the Galactic limit by 32\% for ordinary evaporation and relaxes it by 30\% in the MB example. With the SPI template the corresponding changes are a tightening by 36\% and a relaxation by 27\% ($\mathcal R=0.638$ and 1.270). In the latter case the tail supplies 5.45\% of the predicted counts in the limiting channel, 3.28--4.42 MeV.

\begin{figure*}[!t]
\centering
\begin{minipage}[c]{.323\textwidth}
\centering
\includegraphics[trim=542bp 0 0 0,clip,width=\linewidth]{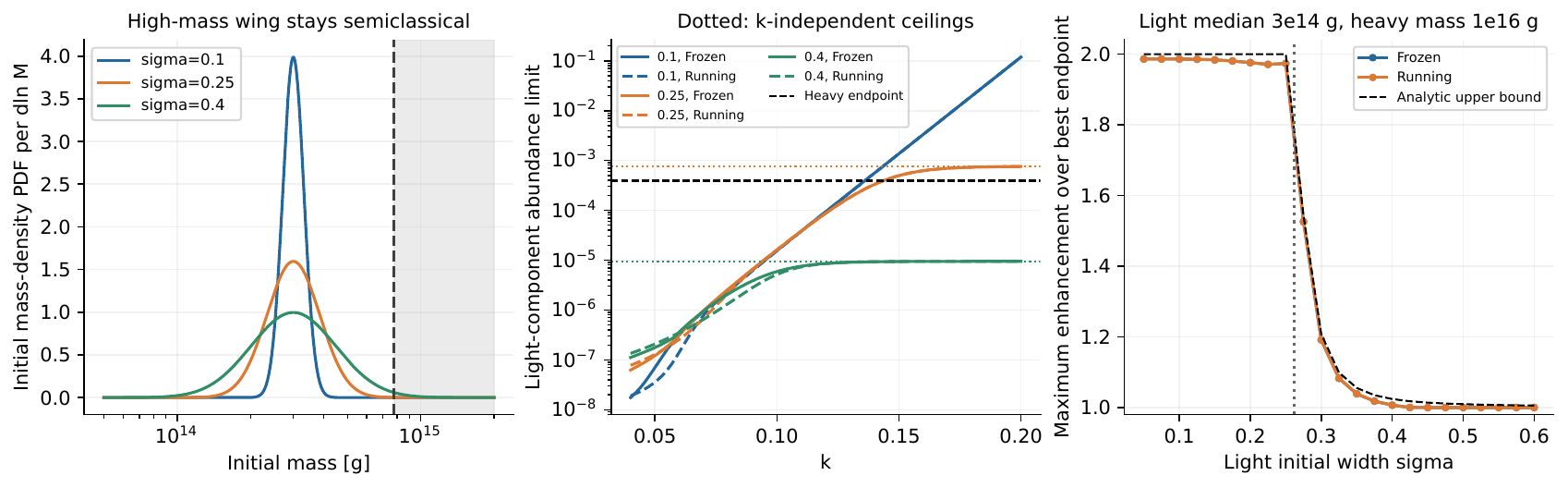}\\
{\small (a) Galactic mixture}
\end{minipage}\hfill
\begin{minipage}[c]{.673\textwidth}\centering
\includegraphics[width=\linewidth]{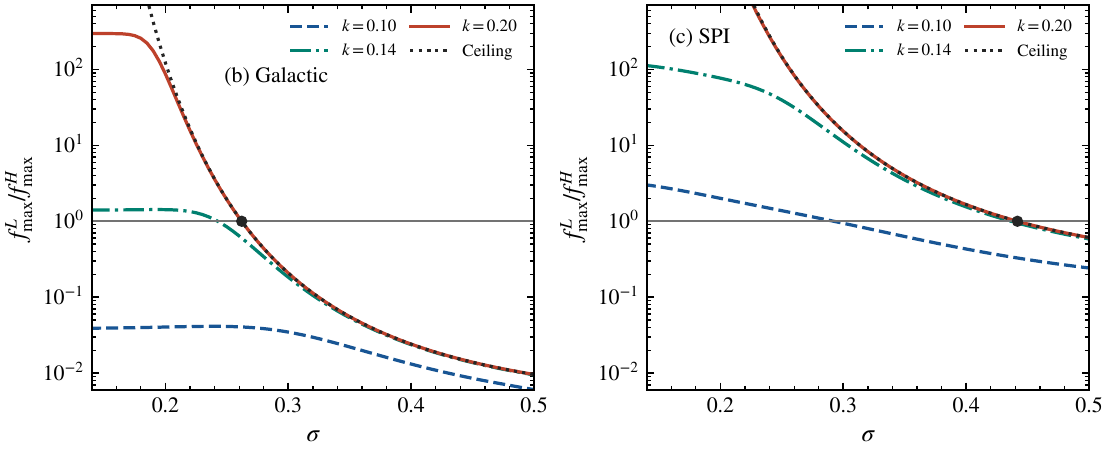}
\end{minipage}
\caption{A lognormal light peak with initial median $3\times10^{14}\,\mathrm{g}$ and a monochromatic heavy component at $10^{16}\,\mathrm{g}$, for $q=0.5$. (a) Largest Galactic mixture limit relative to the weaker single-component limit, optimizing the mixture over the sampled range $0.02\le k\le0.20$. The dashed line gives the bound from Eqs.~\eqref{eq:mixture_bound} and \eqref{eq:floor}. (b),(c) Light-only limit for sharp Running evolution divided by the heavy-only limit in the same data set. The dotted curve gives the corresponding ratio for the ceiling in Eq.~\eqref{eq:floor}. Dots mark equality with the heavy-only limit.}
\label{fig:width}
\end{figure*}

\section{Discussion and summary of results}\label{sec:robust}

\subsection{Evaporation prescription and truncation mass}
\label{sec:smooth}

For the broad lognormal at $M_{\rm ref}=10^{15}\,\mathrm{g}$ and $p=0.20$, Running gives $\mathcal R=1.033$ at $k=0.08$. The tail carries 10.2\% of the surviving mass and supplies 7.3\% of the photons in the limiting bin. For this cut the critical index is slightly higher for Running than for Frozen evolution. At $p=0.40$ for this distribution, both crossings lie near $k=0.058$, with the Running crossing slightly lower. Close to the survival boundary a narrow mass interval can supply appreciable radiation while carrying very little mass. The crossing is sensitive to how this interval is resolved. We integrate separately on either side of each physical boundary as described in Appendix~\ref{sec:clock}.

For the broad lognormal at $k=0.07$ and $q=0.5$, including the tail relaxes the limit for $0.173\lesssim p\lesssim0.417$ in Frozen and $0.245\lesssim p\lesssim0.413$ in Running. Once the cut exceeds $M_{\rm tr}$ it also removes bright semiclassical emitters. Among the sharp-onset cases with a relaxation, the largest sampled value of $\mathcal R$ occurs when the cut coincides with $M_{\rm tr}$.

A gradual onset matters most for PBHs that have only recently reached $qM_i$, as in the rotating example of Sec.~\ref{sec:spin}. For nonrotating PBHs we let the rate approach the Running value over an interval $\delta$ in $\ln M$ below $qM_i$. Interpolating the logarithm of the suppression factor gives the geometric profile, while interpolating the factor itself gives the arithmetic profile (Appendix~\ref{sec:clock}). For the broad lognormal at $q=0.5$ and $k=0.07$, the maximum of $\mathcal R$ as we vary the cut falls from 1.128 for sharp onset to 1.104 and 1.106 for the two profiles at $\delta=0.05$. The crossing also depends on the observing band. For a cut at $M_{\rm tr}$, sharp Running evolution gives $k_c\simeq0.058$ in the Galactic compilation and $0.069$ with SPI. Smoothing the transition with the geometric profile and $\delta=0.05$ shifts these values to $0.060$ and $0.072$, respectively. At $k=0.10$ the smooth profile still gives a relaxation of 26\% and 23\%.

Broadening an untruncated lognormal distribution from $\sigma=0.5$ to 1 changes both wings. We compare the abundance limit for the broader distribution with that for the narrower one at fixed median. For this ratio and for the full-to-cut ratio, we count a reversal if the ratio rises from below 0.95 to above 1.05 as $k$ increases, with both data sets meeting the criterion at the same pair of indices. For sharp onset and a cut at $p=0.20$, 85 of 144 sequences satisfy this criterion. Only 5 of 48 sequences do so for the two untruncated distributions. The change on the high-mass side can therefore affect whether a reversal occurs.

\subsection{Finite width of a mass peak}
\label{sec:dilution}

Even if low-mass PBHs emit negligibly, the extent to which they dilute the signal is limited by the mass they retain. Let $p_{\rm tr}$ be the initial mass fraction below $M_{\rm tr}$ and $R_{\rm SC}$ the surviving mass integral above it. For PBHs that have reached onset, $M_0\le qM_i$, so their surviving mass integral is at most $qp_{\rm tr}$. For $M_{\rm cut}\le M_{\rm tr}$, the cut retains the entire semiclassical population. Let $R_{\rho,>}$ be the surviving mass integral above $M_{\rm cut}$, with the original weight $\psi$. Positivity of the photon source gives
\begin{equation}
 \mathcal R\le\frac{R_{\rho,\rm full}}{R_{\rho,>}}
 \le1+\frac{qp_{\rm tr}}{R_{\rm SC}}.
 \label{eq:dilution}
\end{equation}
The first inequality holds even when the limiting bin changes. The second requires that all semiclassical emitters be retained. For the broad lognormal with $M_{\rm ref}=10^{15}\,\mathrm{g}$ the upper bounds are 1.0690, 1.3583 and 2.0781 for $q=0.1$, 0.5 and 0.9, respectively. Increasing $q$ moves $M_{\rm tr}$ to larger masses. The ratio approaches the bound at $M_{\rm cut}=M_{\rm tr}$ when the suppressed PBHs retain nearly $qM_i$ and emit very few photons.

A light peak of finite initial width can extend across $M_{\rm tr}$. PBHs in the wing above this boundary still radiate semiclassically. Their emission sets a lower bound on the photon rate even when emission below the boundary is strongly suppressed. From $\mathcal Q_b\ge\mathcal Q_{{\rm SC},b}$ and $R_\rho\le qp_{\rm tr}+R_{\rm SC}$ it follows that
\begin{equation}
 f_{\max}^L\le
 \left[\max_b\frac{\mathcal K_b\mathcal Q_{{\rm SC},b}}
 {qp_{\rm tr}+R_{\rm SC}}\right]^{-1}\equiv f_{\rm ceil}^L.
 \label{eq:floor}
\end{equation}
The bound is independent of $k$. The ratio of the mixed limit to the weaker single-component limit is at most $\min(2,1+f_{\rm ceil}^L/f_{\max}^H)$ by Eq.~\eqref{eq:mixture_bound}.

Figure~\ref{fig:width}(a) shows that the increase in the allowed total abundance becomes smaller as the light peak broadens. The Galactic compilation gives $f_{\max}^H=3.93\times10^{-4}$ for the heavy component alone. Once the semiclassical wing brings the upper bound on the light component below this value, stronger suppression of lighter PBHs cannot restore the increase possible for two narrow peaks. For a lognormal light peak with median initial mass $M_{L,c}$, define
\begin{equation}
 \nu=\frac{\ln(M_{\rm tr}/M_{L,c})}{\sigma},\qquad
 p_{\rm SC}=\frac12\,{\rm erfc}\!\left(\frac{\nu}{\sqrt2}\right).
 \label{eq:wingprob}
\end{equation}
Here $p_{\rm SC}$ is the initial mass fraction still outside the MB phase. For $\nu\gg1$ it falls as $\exp(-\nu^2/2)/(\sqrt{2\pi}\nu)$. A small change in width can therefore have a large effect on the number of emitters. At large $k$ most of the photons come from the lower end of this wing, where the PBHs have lost the most mass.

In Fig.~\ref{fig:width}(b,c) we divide both the light-only limit and its ceiling by the heavy-only limit for each data set. Define $\sigma_{\rm eq}$ by $f_{\rm ceil}^L(\sigma_{\rm eq})=f_{\max}^H$. For the masses and $q$ in the figure we obtain $\sigma_{\rm eq}=0.2621$ in the Galactic compilation and 0.4417 with SPI. At equality the fractions above $M_{\rm tr}$ are $1.425\times10^{-4}$ and 0.0157, respectively. The limiting bands are EGRET 100--150 MeV and SPI 3.28--4.42 MeV. At $\sigma=0.30$ and $k=0.20$, for example, $f_{\max}^L/f_{\max}^H$ is 0.208 in the compilation and 15.4 with SPI. The same semiclassical population contributes to both signals, but its brightness relative to a $10^{16}\,\mathrm{g}$ PBH depends strongly on energy.

The bound survives a gradual onset because the population above $M_{\rm tr}$ remains unchanged. PBHs still in transition can strengthen the actual limit considerably. At $\sigma\simeq0.262$ and $k=0.20$, the light-only Galactic limit is $3.92\times10^{-4}$ for sharp Running evolution. With $\delta=0.05$ it falls to $5.96\times10^{-5}$ for the geometric profile and $3.18\times10^{-4}$ for the arithmetic one. PBHs in transition supply about 84\% and 15\% of the photons in the limiting EGRET bin, respectively. Changing the semiclassical mass-loss rate shifts the boundary itself. The tabulated mass-loss rate gives $M_*=7.53\times10^{14}\,\mathrm{g}$, above the usual estimate of $5\times10^{14}\,\mathrm{g}$~\cite{N_carr2010new}. Moving the onset to smaller masses brings more PBHs in the light peak into the semiclassical regime. A fixed cut can then remove bright emitters on both sides of the transition and the reversal can disappear (Appendix~\ref{sec:clock}).

\subsection{Summary of results}

In Table~\ref{tab:results} we present a summary of the results obtained in the present work.

The effect of the low-mass tail depends on the position of the cut relative to the onset mass. For the lognormal distribution in Fig.~\ref{fig:spi-check}, the reference evaporation rate gives $\mathcal R=0.681$ for Hawking evaporation and $1.303$ for Running evolution at $k=0.10$.

Keeping the original cut fixed, we obtain $0.371$ and $0.519$ for the 200 MeV quark threshold, and $0.279$ and $0.457$ in the pion model. When the cut follows the onset mass of each model, the corresponding ratios become $0.843$ and $1.181$, and $0.715$ and $1.173$, respectively.

\begin{table*}[tp]
\caption{Summary of the main results. Unless stated otherwise, $q=0.5$ and
$M_{\rm tr}=7.76\times10^{14}\,\mathrm{g}$ for nonrotating PBHs. The
$-32\%$/$+30\%$ values arise for a cut at $M_{\rm tr}$ with the
default mass-loss table. This cut gives the largest relaxation at $k=0.10$.
For a $20\%$ cut, $\mathcal{R}$ is only $1.033$ at $k=0.08$.}
\label{tab:results}
\small
\begin{tabular}{|c|c|c|c|}
\hline\hline
Topic & Setup & Result & Key numbers \\
\hline

\rtA{\textbf{Monochromatic, extragalactic} (Fig.~1)}
& \rtB{Nonrotating and rotating PBHs, $q=0.5$}
& \rtC{At $k=2$ the $a_*=0$ limit at high masses matches Thoss et al.~\cite{N_thoss2024breakdown}. The
  spin ordering depends on mass. At large mass the curves for different $k$ overlap.}
& \rtD{At $8.43\times10^{14}\,\mathrm{g}$: $3.92\times10^{-8}$ ($a_*=0$),
  $2.85\times10^{-8}$ (0.9), $3.57\times10^{-8}$ (0.9999). For $k=3$ the limit
  at $10^{3}\,\mathrm{g}$ exceeds 1.} \\[8pt]
\hline
\rtA{\textbf{Spin and MB onset} (Fig.~2)}
& \rtB{Galactic limits, Running, $k=0.07$}
& \rtC{Higher initial spin moves the onset mass to larger $M_i$, so a rotating
  PBH can already be burdened while a nonrotating one still radiates.}
& \rtD{$M_{\rm tr}=7.76$ ($a_*=0$), $8.15$ (0.5),
  $9.74\times10^{14}\,\mathrm{g}$ (0.9). Residual spin at onset: $0.013$ and
  $0.064$. At $8.51\times10^{14}\,\mathrm{g}$ the limits are
  $2.56\times10^{-5}$ (burdened) versus $1.07\times10^{-7}$.} \\[8pt]
\hline
\rtA{\textbf{Spin effect under smoothing}}
& \rtB{Gradual onset, $\delta=0.05$, $M_i=9.70\times10^{14}\,\mathrm{g}$}
& \rtC{The spin effect reverses: the rotating PBH is brighter.}
& \rtD{$1.36\times10^{-7}$ ($a_*=0.9$) versus $1.97\times10^{-7}$
  (nonrotating). Sharp onset gave $3.19\times10^{-5}$.} \\[8pt]
\hline
\rtA{\textbf{Minimum MB index}}
& \rtB{$f_{\rm PBH}=1$, Galactic}
& \rtC{The required $k$ is almost independent of spin.}
& \rtD{$k\approx0.211\to0.189$ over $(4.30$--$7.50)\times10^{14}\,\mathrm{g}$.
  No spin dependence resolved at $\Delta k\simeq4\times10^{-4}$.} \\[8pt]
\hline
\rtA{\textbf{Dichromatic, extragalactic} (Figs.~3--4)}
& \rtB{Source weights (Fig.~3) and present fractions (Fig.~4)}
& \rtC{The light peak sets a nearly horizontal limit at large $M_2$, with
  $f_2^{\max}\propto 1/\eta$. With present-abundance normalisation,
  $f_{\rm PBH}^{\max}\simeq(1+r)f_L^{\max}/r$.}
& \rtD{At $r=1$ the limit is $1.60\times10^{-6}$.} \\[8pt]
\hline
\rtA{\textbf{Dichromatic critical index} (Eqs.~22--26, Fig.~5)}
& \rtB{$M_{L,i}=3\times10^{14}\,\mathrm{g}$, $M_{H,i}=10^{16}\,\mathrm{g}$}
& \rtC{$k_c$ is the index above which adding light PBHs weakens the limit. The
  allowed abundance can exceed the weaker single-component limit by at most a
  factor~2.}
& \rtD{$k_c\approx0.088$--$0.136$, depending on $w$. Limits coincide at
  $k\simeq0.13571$ ($3.93\times10^{-4}$). The mixture reaches
  $7.82\times10^{-4}$.} \\[8pt]
\hline
\rtA{\textbf{Dichromatic, Galactic} (Fig.~6a)}
& \rtB{$M_{L,i}=4\times10^{14}\,\mathrm{g}$, $M_{H,i}=10^{15}\,\mathrm{g}$,
  Running}
& \rtC{The light peak tightens the limit at small $k$ and weakens it at large
  $k$.}
& \rtD{$k=0.05$: the light peak gives $38\%$ of photons and $27\%$ of mass, so
  the limit drops $15\%$. $k=0.10$: $<1\%$ of photons and $37\%$ of mass, so
  it rises $\approx58\%$. Crossing at $k=0.052$--$0.053$.} \\[8pt]
\hline
\rtA{\textbf{Continuous, tail effect} (Figs.~6b, 8)}
& \rtB{Lognormal, $M_{\rm ref}=10^{15}\,\mathrm{g}$, $\sigma=1$. Fig.~6(b): $p=0.20$. Fig.~8: $M_{\rm cut}=M_{\rm tr}$ ($p\simeq0.40$).}
& \rtC{Restoring the tail tightens the limit under Hawking evaporation and
  relaxes it under MB.}
& \rtD{Hawking: $\mathcal{R}=0.681$ (tail $0.79\%$ of mass, $32.5\%$ of
  photons). MB, $k=0.10$: $\mathcal{R}=1.303$ ($25.6\%$ of mass, $3.0\%$ of
  photons). SPI: $0.638$ and $1.270$. Retained component: $0.970$.} \\[8pt]
\hline
\rtA{\textbf{Reversal brackets}}
& \rtB{Frozen and Running, $M_{\rm ref}=10^{15}\,\mathrm{g}$ (see Fig.~6b for Running at $p=0.20$)}
& \rtC{The sign of the tail effect flips at small $k$. For the broad lognormal at
  $p=0.20$, the flip moves to larger $k$ for Running.}
& \rtD{Flip at $k=0.05$--$0.06$ (LN $\sigma=0.5$, $p=0.10$; GCC, $p=0.20$) and
  $0.06$--$0.07$ (LN $\sigma=1$, $p=0.20$). Running: $0.070$--$0.075$.} \\[8pt]
\hline
\rtA{\textbf{Dilution and wing bounds} (Eqs.~30--31)}
& \rtB{Cut at $M_{\rm tr}$}
& \rtC{The relaxation is bounded by the dilution of surviving mass. The
  high-mass wing bounds the whole population independently of $k$.}
& \rtD{Maximum $\mathcal{R}=1.0690$, $1.3583$, $2.0781$ for $q=0.1$, $0.5$,
  $0.9$. Wing-bound equality width $\sigma_{\rm eq}=0.262$ (Galactic),
  $0.442$ (SPI).} \\[8pt]
\hline
\rtA{\textbf{Model dependence} (Table~\ref{tab:clock}, App.~\ref{sec:clock})}
& \rtB{Alternative mass-loss tables}
& \rtC{Changing the QCD degrees of freedom shifts the survival and onset
  masses. In the pion test a fixed cut removes the reversal.}
& \rtD{$M_*=7.53$ (tabulated), $5.61$ (quark threshold),
  $5.33\times10^{14}\,\mathrm{g}$ (pion). Pion test with the original cut:
  $\mathcal{R}=0.279$ and $0.457$ (no reversal); with its own onset cut:
  $0.715$ and $1.173$. At $k=1$: $\mathcal{R}=1.152$ ($p=0.20$) and $1.358$
  (onset cut).} \\
\hline\hline
\end{tabular}
\end{table*}
\newpage
\section{Conclusions and final remarks}
\label{sec:end}

In the present work we have studied how memory burden (MB) changes the diffuse gamma-ray limits on
primordial black holes (PBHs) when spin, two-component mass functions and
continuous mass functions are included in the analysis. For nonrotating monochromatic PBHs, the
extragalactic limits at high masses agree well with those of Thoss et al.~\cite{N_thoss2024breakdown} at
$k=2$.

At larger masses most of the emission precedes onset, and thus the limits
barely depend on $k$. For the adopted evaporation rate, the Galactic limits require $k\simeq0.19$--$0.21$ for PBHs to account for all dark matter over the initial mass range $(4.3$--$7.5)\times10^{14}\,\mathrm{g}$. All three spin populations have reached the MB phase in this interval, and the differences in the required $k$ are comparable to our numerical resolution.

It is important to point out that spin matters through the onset mass rather than through $k$. At $q=0.5$,
raising the initial spin from $0$ to $0.9$ moves the onset mass from
$7.76\times10^{14}\,\mathrm{g}$ to $9.74\times10^{14}\,\mathrm{g}$ (about
$+25\%$), although the residual spin at onset is only about $0.06$.

On the other hand, for the instantaneous onset, a rotating PBH in this window is already burdened today,
while a nonrotating one will still radiate. At $8.51\times10^{14}\,\mathrm{g}$ and
$k=0.07$, the Galactic limits are $2.56\times10^{-5}$ and $1.07\times10^{-7}$,
respectively. Near the onset boundary, at $9.70\times10^{14}\,\mathrm{g}$, smoothing with $\delta=0.05$ lowers the rotating limit from $3.19\times10^{-5}$ to $1.36\times10^{-7}$, below the nonrotating limit of $1.97\times10^{-7}$. At $8.51\times10^{14}\,\mathrm{g}$ the ordering is unchanged.

For a two-peak mass function, normalised to the total present abundance, we
used the Frozen prescription to derive the MB index $k_c$ above which adding light PBHs weakens the Galactic
limit [Eq.~\eqref{eq:kc}]. The allowed abundance can exceed the weaker
single-component limit by at most a factor of two [Eq.~\eqref{eq:mixture_bound}].

In
the benchmark with peaks at $3\times10^{14}\,\mathrm{g}$ and
$10^{16}\,\mathrm{g}$, the single-component limits coincide at
$k\simeq 0.136$, and the mixture reaches $7.82\times10^{-4}$, close to this
ceiling.

For continuous mass functions at fixed present abundance, a low-mass tail
tightens the limit if it supplies a larger share of the photons in the common limiting bin
than of the surviving mass, and relaxes it for a smaller share
[Eq.~\eqref{eq:sign}].

For a lognormal with median $10^{15}\,\mathrm{g}$ and
$\sigma=1$, cut at the onset mass, restoring the tail tightens the limit by
$32\%$ under ordinary evaporation, and relaxes it by $30\%$ for $k=0.10$
($-36\%$ and $+27\%$ with the SPI template).

Under MB the tail carries
$25.6\%$ of the surviving mass, but only $3\%$ of the photons. In the limit of strong suppression,
pure dilution is bounded by Eq.~\eqref{eq:dilution}
($\mathcal R\le1.3583$ for $q=0.5$ in this example). For a $20\%$ cut at
$k=0.08$, the Galactic limit increases by only about $3\%$. The high-mass wing of the distribution still bounds the
whole population, independently of $k$ [Eq.~\eqref{eq:floor}].

The results obtained in the present work rest on several essential assumptions. In our benchmark the onset is sharp (or narrowly smoothed) at half the initial mass. The tabulated mass-loss rate gives
a survival mass of $7.53\times10^{14}\,\mathrm{g}$, whereas QCD-motivated
variants give $(5.3$--$5.6)\times10^{14}\,\mathrm{g}$. In both variants, the reversal disappears at the original cut and reappears when the cut follows the shifted onset mass. Moreover, Kerr emission and spin-down use BlackHawk
greybody factors. The photon attenuation and cascades are neglected, which influences
the LHAASO-limited extragalactic branches. Finally, in the examples of Fig.~6 the reversal occurs at
$k\approx 0.05$--$0.07$, below the $k\simeq0.19$--$0.21$ required for monochromatic PBHs in the mass range studied in Sec.~\ref{sec:spin} to account for all the dark matter.

Future gamma-ray observations from the MeV scale to hundreds of TeV, combined
with neutrino, BBN and CMB limits, will test these scenarios. A treatment of
finite-width transitions, an entropy-based onset for Kerr PBHs, and a
QCD-consistent evaporation table would sharpen the predictions.

\section*{Data availability}
The analysis uses tabulated photon spectra and published diffuse gamma-ray measurements. The authors retain the bin tables, population limits and analysis scripts used for the comparisons reported here.

\section*{Acknowledgements}
This work is supported by the National Natural Science Foundation of China (NSFC)
under Grant Nos. 12675143 and 12275367, the Fundamental Research Funds for the Central Universities,
and the Sun Yat-Sen University Science Foundation.

\appendix
\section{Numerical Methods and Model Dependence}
\label{sec:clock}

We use the mass-loss tables and secondary spectra of \textsc{BlackHawk} v2.3~\cite{N_arbey2019blackhawk,T_ArbeyAuffinger2021}. For the evolved populations the secondary spectra use HAZMA below a Hawking temperature of $0.1\,\mathrm{GeV}$ and HERWIG above it~\cite{T_CooganHazma2020,R_Herwig2016}. The nonrotating library covers emission temperatures up to $95\,\mathrm{GeV}$. We integrate the interpolated mass-loss rate separately before and after onset. For the continuous distributions we divide the initial-mass integral at the survival and onset boundaries and at changes of spectral interpolation interval. Evaporated objects have zero weight in both present-day integrals. For Running evolution and ordinary Hawking evaporation, both the surviving mass and photon integrals have a lower present-mass cutoff of $1.11\times10^{11}\,\mathrm{g}$, set by the spectral library. Bounding the photon emission from the omitted interval by the available evaporation power gives $0.6576<\mathcal R<0.6808$ for Hawking evaporation and $1.2692<\mathcal R<1.3035$ for Running evolution at $k=0.10$ in the Galactic examples of Fig.~\ref{fig:spi-check}. The corresponding bounds span unity for the Running SPI example and for the Galactic $20\%$ cut at $k=0.08$. The surviving mass and photon response use the same initial distribution before division by $R_\rho$. For the wing bound we integrate up to $10^{18}\,\mathrm{g}$ and count the entire initial mass above this value as surviving, omitting its nonnegative photon contribution. Both choices preserve the direction of Eq.~\eqref{eq:floor}. In the convergence tests, refining the spectra and the population integrals changed the tested full-to-cut ratios by less than $2\times10^{-4}$ in relative terms. For the narrow lognormal ($\sigma=3\times10^{-4}$), the limits agree with the monochromatic ones to within $2.2\times10^{-6}$ in relative terms away from the sharp onset at the masses tested. Tightening the tolerance in the Kerr evolution changes the present mass by at most $4.6\times10^{-7}$ in relative terms. For SPI we integrate the photon spectra over 377 incident-energy intervals before applying the response.

In Sec.~\ref{sec:smooth} we vary the cut for the three distributions in Fig.~\ref{tail:fig:full_constraints}, taking $M_{\rm ref}/(10^{15}\,\mathrm{g})=0.631,1,1.585$, $q=0.1,0.5,0.9$ and $k=0.05,0.075,0.10,0.15,0.20$ for both sharp-onset prescriptions. We include $M_{\rm tr}$ among the cuts. The comparison at fixed $p=0.20$ uses eight logarithmically spaced reference masses from $6.31\times10^{14}$ to $1.85\times10^{15}\,\mathrm{g}$, $q=0.3,0.5,0.7$ and 17 values of $k$ between 0.02 and 0.20. This gives 48 sequences for each of the three distributions. We pair the two lognormals at the same mass and $q$ for each prescription.

Previous studies have compared gradual and instantaneous onset in MB phenomenology, including in BBN and CMB constraints~\cite{T_DvaliZantedeschiZell2025,T_ZhangYangJin2026,R_Montefalcone2026}. We use a compact mass interval between the semiclassical phase and the Running MB branch. Set $x=\ln(qM_i/M)$, let $u=\min(1,\max(0,x/\delta))$, and use $g=u^2(3-2u)$. The two transition prescriptions are
\begin{align}
 F_{\rm geom}&=\exp[-k\,g\ln S(M)],\\
 F_{\rm arith}&=1-g+gS(M)^{-k}.
\end{align}
In each case $-\dot M=Fv_{\rm SC}(M)$ and $Q_\gamma=FQ_\gamma^{\rm SC}(E;M)$. The rate continuously changes from the semiclassical value at $M=qM_i$ to the Running value at $M=qM_ie^{-\delta}$. In the strong-suppression example $k=1$, the broad lognormal of Fig.~\ref{fig:spi-check} gives $\mathcal R=1.152$ at $p=0.20$ and 1.358 at the onset cut for sharp Running evolution in both data sets. At the latter cut the tail supplies 26.4\% of the surviving mass and negligible emission. This accounts for the approach to the upper bound in Eq.~\eqref{eq:dilution}.

To isolate the dependence on the evaporation time, we varied the low-temperature mass-loss coefficient at fixed photon spectra. The reference table uses thresholds of 2.2, 4.7 and 96 MeV for $u,d,s$, respectively. In one test we raised all three thresholds to 200 MeV. In a separate test we replaced quarks and gluons below $k_{\rm B}T_{\rm H}=100\,\mathrm{MeV}$ by one neutral and two charged pion degrees of freedom~\cite{T_ArbeyAuffinger2021}. Table~\ref{tab:clock} shows the resulting changes in the survival and onset masses and in the widths at which the semiclassical ceiling equals the heavy-only limit.

\begin{table}[!htbp]
\caption{Hawking survival and MB onset masses in $10^{14}\,\mathrm{g}$ for $q=0.5$, and values of $\sigma_{\rm eq}$ for the light peak in Fig.~\ref{fig:width}(b,c).}
\label{tab:clock}
\centering
\begin{tabular*}{\columnwidth}{@{\extracolsep{\fill}}lrrrr@{}}
\toprule
 & $M_*$ & $M_{\rm tr}$ & $\sigma_{\rm eq}^{\rm Gal}$ & $\sigma_{\rm eq}^{\rm SPI}$\\
\midrule
Tabulated & 7.534 & 7.764 & 0.262 & 0.442\\
Quark threshold & 5.613 & 5.684 & 0.168 & 0.250\\
Pion test & 5.325 & 5.482 & 0.155 & 0.229\\
\bottomrule
\end{tabular*}
\end{table}

For the pion test, cutting at its own onset mass gives $\mathcal R=0.715$ for ordinary evaporation and 1.173 for Running at $k=0.10$. The corresponding SPI ratios are 0.720 and 1.160. Holding the original cut at $7.76\times10^{14}\,\mathrm{g}$ instead gives Galactic ratios of 0.279 and 0.457. The removed interval now includes semiclassical emitters between $5.48$ and $7.76\times10^{14}\,\mathrm{g}$. They continue to radiate as $k$ increases. Restoring the tail then tightens both limits.

\bibliographystyle{apsrev4-2}
\bibliography{references}
\end{document}